\documentclass[sn-mathphys]{sn-jnl}
\AtBeginDocument{\setlength{\bibsep}{0.2em}}

\usepackage{amsmath}
\usepackage{comment}
\usepackage{amssymb}
\usepackage{graphicx}
\usepackage{bm}
\usepackage{graphicx}
\usepackage{booktabs}
\usepackage{array}
\usepackage{float}
\usepackage{hyperref}
\usepackage{amsmath,amssymb}
\usepackage{caption}
\graphicspath{{figures/}{./}}

\jyear{2027}%

\begin{document}

\title[Video Game Engagement and Academic Performance at ENMU]{Impact of Video Game Engagement on Academic Performance Among ENMU Students, a Rural Hispanic-Serving Institution}

\author*[1]{\fnm{Prabha} \sur{Shrestha}}\email{prabha.shrestha@enmu.edu}

\author[1]{\fnm{Dipak} \sur{Dulal}}\email{dipak.dulal@enmu.edu}
\equalcont{These authors contributed equally to this work.}

\author[1]{\fnm{Amrit Bahadur} \sur{Thapa}}\email{amrit.thapa@enmu.edu}
\equalcont{These authors contributed equally to this work.}

\author[1]{\fnm{Melody} \sur{Chouinard}}\email{melody.chouinard@enmu.edu}
\equalcont{These authors contributed equally to this work.}

\affil*[1]{\orgname{Eastern New Mexico University}, \orgaddress{\city{Portales}, \state{New Mexico}, \country{USA}}}

\abstract{Research on video gaming and academic performance in higher education has produced mixed findings, with limited attention to rural, Hispanic-serving, and nontraditional student populations. This study examines gaming and self-reported academic performance among 144 students at Eastern New Mexico University, a rural Hispanic-serving institution with a predominantly female and substantially nontraditional student population.

Gaming was nearly universal (88.2\%, 95\% CI [81.9, 92.5]) but light, with weekly gaming time ranging from 4.5 to 7.7 hours across all possible combinations of frequency and duration. This level was below thresholds previously associated with poorer academic performance. Gaming rarely disrupted academics, with 92.2\% reporting never skipping class because of gaming, and self-reported GPA was high.

Because the data consist of grouped totals, the association between gaming and academic performance cannot be identified. We report the range of relationships consistent with the data, including no association, and show that the sample could not detect the effect sizes reported in prior research. The study contributes evidence from an understudied population while distinguishing between an association not found and one that cannot be identified.}

\keywords{video games, academic performance, higher education, nontraditional students, Hispanic-serving institutions, partial identification}

\maketitle

\section{Introduction}

Video game play is common in student life, but its academic significance in higher education remains unsettled. A systematic review of 27 studies found that pre-2015 work identified problematic gaming as a factor in poor academic performance, whereas more recent studies instead identify poor performance as a cause of problematic gaming \cite{alzahrani2024}. A longitudinal study of 477 males at a first-year liberal arts college found video game addiction negatively correlated with college engagement, GPA, and drug and alcohol violations \cite{schmitt2015}. Among 91 Portuguese higher-education students, internet gaming disorder was associated with poorer mental health, with academic performance, gaming disorder, and interpersonal support all emerging as predictors \cite{pires2025video}, and it has also been linked to aggression, impulsivity, and suicidal ideation \cite{lail2026prevalence}. Studied more broadly, however, effects are more complex and not always negative \cite{ventura2012}: well-being is moderated by violence, social interaction, and physical activity rather than by gaming behavior itself \cite{halbrook2019when}.

Work on mobile and problematic gaming reinforces this inconsistency. Among 739
Taiwanese undergraduates, mobile game addiction was negatively associated with
academic performance, though students with high mobile self-efficacy were
resistant to it \cite{chu2022}. In 348 Lebanese university students, ADHD symptoms predicted gaming disorder more strongly in females than males, ADHD
possibly acting as an intermediary between gaming disorder and academic
performance \cite{hawi2024}. Among 428 students in Oman, depression,
gaming-related expenditure, hours spent gaming, maternal education, and
academic performance were associated with addiction risk \cite{alazizi2026},
and among 502 Bangladeshi students aged 6-17, those without online games
addiction had higher academic performance \cite{anjum2024}.

Other studies find no such relationship. The association between video game
addiction and academic achievement were not significant among 370 Turkish high
school students \cite{sahin2016}; gaming tendency was unrelated to GPA among
382 undergraduates at Texas Woman's University, though problematic gaming
predicted lower psychological well-being and poorer technology boundary
management \cite{camaganacan2023}; and gaming habits were uncorrelated with GPA
change among 116 first-semester students \cite{marino2019}. High-achieving
students at a small Saudi university played more while maintaining high grades
\cite{adzic2021}, and of 319 undergraduates at a southeastern university, the
252 with GPA data showed moderate selective play (11-50 hours) associated with
a higher GPA than low selective play (0-10 hours) \cite{ventura2012}. In 2,853
upper secondary students, pathological gaming had no direct effect on academic
initiative or GPA \cite{kristensen2024}. Gaming may therefore relate to
academic outcomes indirectly, through mental health and technology management,
rather than through gamer status alone, with decrement concentrated at high
exposure, above roughly ten hours per week \cite{shirshov2023} and around
thirty \cite{mahmud2023}, and sleep loss a documented pathway \cite{hawi2018}.

Important demographic gaps exist in university studies, which often focus on traditional-age or first-year students in male-skewed, geographically specific samples, limiting generalizability. For example, male gamers in an Indian medical student sample scored lower than non-gamers, with no similar disadvantage for females \cite{suryawanshi2021}. Nontraditional students and rural Hispanic-serving institutions are under-researched. Among rural Michigan students in grades 8–11, internet access quality affected online activity and academic performance \cite{hampton2021}. Additionally, 37 female Saudi university students believed gaming enhanced problem-solving, time management, emotional regulation, teamwork, and communication skills \cite{alwhaibi2026exploring}.

We examine the relationship between video game engagement and self-reported academic performance at Eastern New Mexico University, a rural Hispanic-serving institution. Our cross-sectional survey involved 144 students, noted for a high prevalence of gamers, a substantial number of nontraditional students, and a majority-female demographic. Because we used aggregated marginal tables for analysis, we report the identified association between gaming and performance, distinguishing between associations that were not found and those that could not be identified.

\section{Methods}

\subsection{Study, Design, Participants, and Measures}

This study was approved by the Human Subjects Committee at Eastern New Mexico University, in accordance with DHHS guidelines and APA ethical standards.

A cross-sectional survey was conducted at ENMU Portales during Spring 2026. An online survey was distributed to undergraduate and graduate students, offering voluntary, anonymous participation and an informed consent statement. The final sample included 144 students, with item-level non-response rates ranging from 0\% to 9.0\%.

Academic performance was self-reported and covered GPA, classification, study hours, assignment completion, attendance, and the impact of gaming. Participation in video games included player status, play frequency, daytime hours, genre preferences, social mode, and use of educational games. Attitudinal items assessed beliefs about gaming's effects on study habits and stress management. Demographic data included age, gender identity, race, ethnicity, major, classification, year, and household income.

\subsection{Statistical Analysis}

The analyzes used Python 3.12 (\texttt{pandas}, \texttt{numpy}, \texttt{scipy},
\texttt{statsmodels}), two-sided at $\alpha = 0.05$, without imputation.
Categorical items are reported as counts and percentages of each item's
responding base with 95\% Wilson score intervals \cite{wilson1927}, preferred
to Wald intervals because many proportions here lie near the boundary of the
parameter space (88.2\% gamers, 92.2\% never skipping class, 0.7\% GPA below
2.0), where Wald intervals under-cover and can extend outside $[0,1]$;
The exact Clopper-Pearson intervals agreed within 0.9 percentage points. Six
 elements allowed multiple responses and are labeled as such \cite{Jammalamadaka2026Correcting}.

Age, GPA, gaming frequency and duration, and study time were measured as
ordered bands. Means and standard deviations were estimated by midpoint
imputation with Sheppard's correction removing the $h^{2}/12$ variance
inflation from grouping, because these scales terminate in open categories, every estimate was recomputed across a range of top-codes, and the range
reported \cite{yilmaz2021mean}. As a check, a truncated interval-censored maximum likelihood fit
(normal for age and GPA, lognormal for the skewed intensity measures) was
estimated over an exhaustive partition of each variable's support. The
sample distributions in classification, gender, and age were compared with
the enrollment of ENMU-Portales from IPEDS reporting using Pearson goodness-of-fit
tests, with post-stratification weights and Kish design effects.

Because the analyzable data are aggregated marginal tables, the joint distribution of gaming and academic performance is unobserved, and no association measure is point identified; estimating one from marginals alone
would reproduce the ecological inference problem identified by Robinson
\cite{robinson1950}. Rather than impute a joint distribution, we report the
identified set \cite{manski2003}: for a $2 \times 2$ table with row total $R$,
column total $C$, and grand total $N$, the Fr\'{e}chet-Hoeffding inequalities
\cite{frechet1951} bound the interior cell $a$ by
\begin{equation}
\max(0,\; R + C - N) \;\le\; a \;\le\; \min(R,\; C),
\label{eq:frechet}
\end{equation}
and every association measure inherits bounds from \eqref{eq:frechet}. These
are supplemented by a Gaussian copula sensitivity analysis tracing the implied
association against an assumed latent (tetrachoric) correlation, and by a
prior-sensitivity analysis over the single unidentified cell. Minimum
detectable effect sizes were computed at 80\% power using the realized group
sizes \cite{gelman2014}.

\section{Results}

\subsection{Participant Characteristics}

Table~\ref{tab:participants} gives the full profile. The sample was 75.0\%
undergraduate, majority female (62.5\%, 95\% CI [54.4, 70.0]) with 4.9\%
non-binary, and 46.5\% nontraditional [38.6, 54.7]. Estimated mean age was
29.0 years (95\% CI [27.2, 30.7]; $SD = 10.5$, or 10.2 after Sheppard's
correction) with an interpolated median of 23.8, a strongly right-skewed
distribution in which 52.1\% were 18-24 while 12.5\% were 45 or older. On the
multiple-response race item 63.4\% selected White and 32.4\% Hispanic or
Latino. Gamer prevalence was 88.2\% [81.9, 92.5].

The sample matched ENMU-Portales enrollment on all three dimensions available
for comparison: classification (75.0\% versus 74.0\% undergraduate;
$\chi^2(1) = 0.07$, $p = .79$, Cram\'{e}r's $V = 0.02$), gender among those
reporting male or female (66.7\% versus 65.2\% female; $\chi^2(1) = 0.12$,
$p = .73$, $V = 0.03$), and age (52.1\% versus 51.5\% under 25;
$\chi^2(1) = 0.02$, $p = .90$, $V = 0.01$). All standardized residuals were
below $|0.4|$ and post-stratification produced Kish design effects of 1.001 or
lower, so unweighted figures are reported throughout. The 6.9\% identifying as
non-binary or declining to disclose have no counterpart in institutional
reporting and are excluded from that comparison.

\begin{table}[htbp]
\centering
\caption{Participant characteristics and self-reported GPA.}
\label{tab:participants}
\small
\setlength{\tabcolsep}{4pt}
\begin{tabular}{@{}llll@{}}
\toprule
Characteristic & $n$ (\%) & Characteristic & $n$ (\%) \\
\midrule
\textit{Age (years)} & & \textit{Race/ethnicity} & \\
\quad 18-24 & 75 (52.1) & \quad White & 90 (63.4) \\
\quad 25-34 & 34 (23.6) & \quad Hispanic or Latino & 46 (32.4) \\
\quad 35-44 & 17 (11.8) & \quad Am.\ Indian / AK Native & 11 (7.7) \\
\quad 45-54 & 15 (10.4) & \quad Black / African American & 9 (6.3) \\
\quad 55-64 & 3 (2.1) & \quad Asian / Asian American & 4 (2.8) \\
\textit{Gender identity} & & \quad Native Haw.\ / Pac.\ Isl. & 1 (0.7) \\
\quad Female & 90 (62.5) & \textit{Enrollment} & \\
\quad Male & 45 (31.2) & \quad Traditional & 79 (54.9) \\
\quad Non-binary & 7 (4.9) & \quad Nontraditional & 67 (46.5) \\
\quad Not disclosed & 3 (2.1) & \quad Undergraduate & 108 (75.0) \\
 & & \quad Graduate & 36 (25.0) \\
\addlinespace
\multicolumn{4}{@{}l}{\textit{Self-reported GPA}} \\
\quad Below 2.0 & 1 (0.7) & \quad 3.1-3.5 & 38 (26.4) \\
\quad 2.0-2.5 & 8 (5.6) & \quad 3.6-4.0 & 77 (53.5) \\
\quad 2.6-3.0 & 23 (16.0) & & \\
\bottomrule
\end{tabular}
\end{table}

\subsection{Gaming Patterns}

Play was distributed across the week rather than concentrated, with an
estimated mean frequency of 3.0 days per
week (95\% CI [2.8, 3.2]; $SD = 1.2$); 67.4\% reported playing evenly across
the week, 38.6\% on weekends, and 9.8\% on school days. Session length was
modest, with an estimated mean daily duration of 2.1 hours (95\% CI
[1.8, 2.3]) and only 7.2\% playing five or more hours [4.0, 12.8].

Because frequency and duration were collected as separate items, their joint
distribution is unobserved, so total weekly exposure is not point identified.
Bounding the mean across all possible couplings gives an identified interval
of 4.5 to 7.7 hours per week, with 6.1 hours under independence
(Fig.~\ref{fig:exposure}a). This interval is reported in place of a point
estimate because no coupling assumption is testable from these data.

Evening play predominated (78.8\% [71.1, 84.9]) and 42.4\% played late at
night [34.3, 51.0], against 28.0\% afternoon and 6.1\% morning play. Play was
predominantly solitary: 75.8\% single-player [67.8, 82.3], versus 31.1\% with
friends and 15.9\% online with strangers. Genre preferences were broad,
averaging 3.2 selections per respondent, led by multiplayer or online games
(49.2\%), action (43.2\%), role-playing (39.4\%), survival and strategy
(37.1\% each), and simulation (35.6\%).

\subsection{Academic Indicators}

\begin{figure}[htbp]
  \centering
  \includegraphics[width=\textwidth]{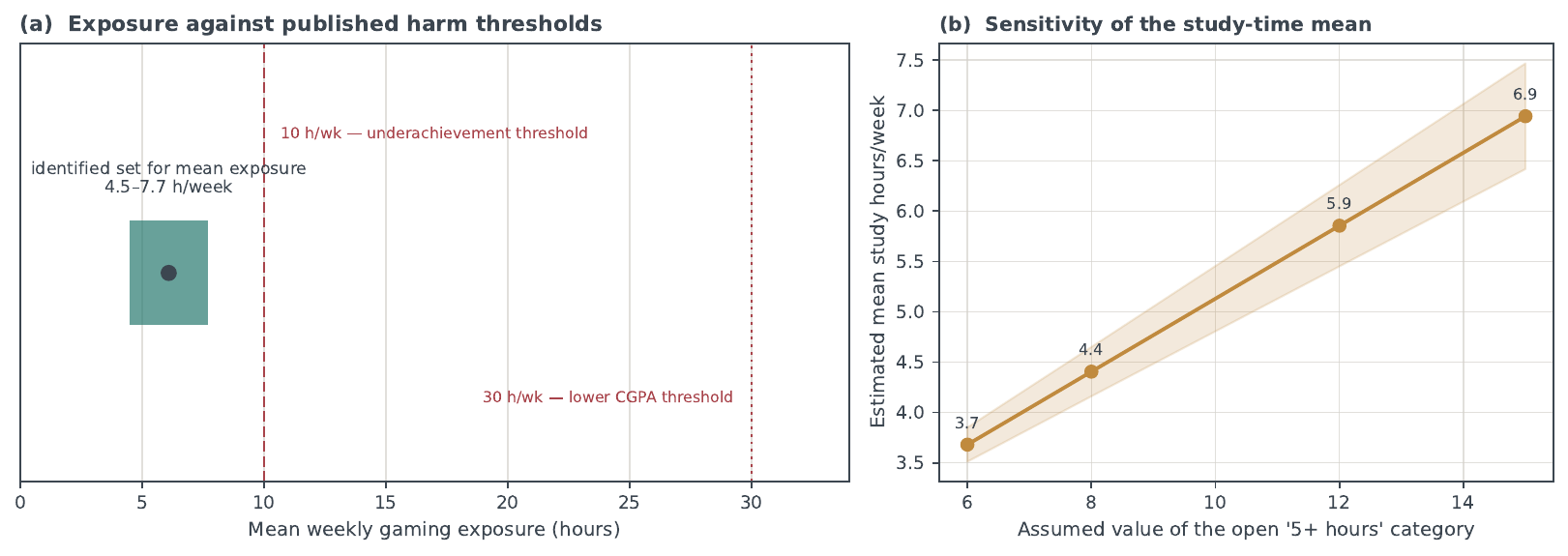}
  \caption{%
    (a) Identified set for mean weekly gaming exposure against the thresholds at which prior research reports academic decrement. 
  (b) Sensitivity of mean study time to the open top-category value.%
  }
  \label{fig:exposure}
\end{figure}

Self-reported GPA was high (Table~\ref{tab:participants}): 53.5\% reported
3.6-4.0 [45.3, 61.4] and a further 26.4\% reported 3.1-3.5, with only 6.3\%
at or below 2.5. Estimated mean GPA was 3.42 (95\% CI [3.34, 3.50];
$SD = 0.48$), closely matching the interval-censored maximum likelihood
estimate of 3.43, which does not rely on midpoint imputation. Study time is reported ordinally
rather than as a means: because the top category is
open and holds 36.2\% of the sample, the estimated mean ranges from 3.7 to 6.9
hours per week depending on the top-code assigned (Fig.~\ref{fig:exposure}b).
Educational gaming was essentially absent, with 83.8\% spending under an hour
per school day [76.7, 89.1] and none spending five or more. Perceived academic standing
was strongly positive (mean 5.88 on a seven-point scale, $SD = 1.24$, median
6), with only 7.0\% negative to any degree.

Direct academic disruption was rare: 92.2\% had never skipped a class
because of gaming [86.6, 95.6], and a further 5.0\% rarely (item mean
$1.11/5$), while 64.5\% almost always submit work on time and 24.1\% often
(mean $4.48/5$). Perceived interference was more mixed: 29.1\% never, 40.4\%
rarely, 26.2\% sometimes, 4.3\% often or almost always (mean $2.07/5$).
Attitudes were largely favorable: 85.6\% agreed gaming helps them manage
stress [78.8, 90.5], 86.3\% that they balance gaming and academics
[79.6, 91.1], and 78.4\% that it improves problem-solving [70.9, 84.4], while
the sample split evenly on whether gaming reduces study time (50.4\% agree).
On the multiple-response belief item, 46.0\% saw no academic impact, 40.3\% a
positive impact, and 28.1\% a negative one; nonetheless, 81.4\% would reduce
gaming to improve academic performance [74.2, 87.0].

\subsection{Bivariate Associations and Multivariable Findings}
\label{sec:bounds}

The analyzable data are aggregated marginal tables, so the joint distribution
of gamer status and GPA is unobserved, and their association is not point
identified; the same holds for gaming and study hours. Therefore, we report the
identified set (Table~\ref{tab:bounds}).

With 127 of 144 respondents (88.2\%) gaming and 77 of 144 (53.5\%) reporting a
GPA of 3.6-4.0, \eqref{eq:frechet} admits 18 joint tables. Across these the
proportion of \emph{gamers} achieving 3.6-4.0 is confined to
$[47.2\%, 60.6\%]$, because the high prevalence forces most of the outcome
mass into that row, whereas the \emph{non-gamer} proportion is entirely
unconstrained, spanning $[0\%, 100\%]$, since 17 respondents may be
distributed in any way consistent with the marginals. This asymmetry is the
informative part of the result: the gamer-row estimate is well identified and
can be reported in its own right, whereas the contrast between rows cannot.
The identified set for the risk difference is therefore $[-0.53, +0.61]$ and
for the odds ratio $[0.03, 53.7]$, both containing the null comfortably.
Re-slicing does not recover direction: the better-balanced frequent versus
infrequent contrast yields a \emph{wider} set, $[-0.76, +0.66]$, because set
width scales with the cell range times $(1/n_{1} + 1/n_{0})$ and extreme
prevalence compresses the first factor faster than balance compresses the
second.

A Gaussian copula analysis shows what an identifying assumption would buy: at
$\rho = -0.20$, the implied gap is 14.9 percentage points and 22.1 at
$\rho = -0.30$, both inside the region that this design cannot detect. Because the marginals are observed exactly, the likelihood is flat across the identified
set, so the posterior for the unobserved cell equals whatever prior is placed
on it; under three defensible priors, the posterior probability that gaming is
associated with a lower high-GPA rate ranges only from 0.41 to 0.47. No multivariable models were estimated for the same reason; adjusted associations are unidentified rather than merely imprecise. For transparency, the appropriate model is specified in advance: GPA band regressed on gaming
intensity (days per week and hours per day as ordinal terms) with age, gender,
classification, nontraditional status, and study time as covariates, by
ordinal logistic regression, with late-night play entered separately, given its
hypothesized role in the sleep pathway.

\begin{table}[htbp]
\centering
\caption{Identified set for the association between gamer status and a GPA of
3.6-4.0. Panel A: assumption-free Fr\'{e}chet-Hoeffding bounds. Panel B: the
association implied by an assumed latent (tetrachoric) correlation $\rho$
under a Gaussian copula.}
\label{tab:bounds}
\small
\begin{tabular}{@{}lrrrr@{}}
\toprule
& \multicolumn{2}{c}{P(GPA 3.6-4.0), \%} & & \\
\cmidrule(lr){2-3}
& Gamers & Non-gamers & Risk diff. & Odds ratio \\
\midrule
\multicolumn{5}{l}{\textit{Panel A. Assumption-free bounds}} \\
\quad Lower bound & 47.2 & 0.0 & $-0.528$ & 0.03 \\
\quad Upper bound & 60.6 & 100.0 & $+0.606$ & 53.71 \\
\addlinespace
\multicolumn{5}{l}{\textit{Panel B. Gaussian copula sensitivity}} \\
\quad $\rho = -0.30$ & 50.9 & 73.0 & $-0.221$ & 0.41 \\
\quad $\rho = -0.20$ & 51.7 & 66.6 & $-0.149$ & 0.56 \\
\quad $\rho = -0.10$ & 52.6 & 60.1 & $-0.075$ & 0.75 \\
\quad $\rho = \phantom{-}0.00$ & 53.5 & 53.5 & $+0.000$ & 1.01 \\
\quad $\rho = +0.20$ & 55.3 & 40.1 & $+0.152$ & 1.80 \\
\bottomrule
\end{tabular}
\end{table}

\subsection{Design Analysis}
\label{sec:power}

Given the realized group sizes, the gamer versus non-gamer comparison (127
versus 17) attains 80\% power only for $d = 0.73$, 0.35 GPA points, 2.10
study hours per week, or a 33.9 percentage-point difference in the proportion
achieving 3.6-4.0, and the better-balanced frequent versus infrequent
contrast (42 versus 39) reaches $d = 0.63$. Detecting $d = 0.30$ at the
observed prevalence would require roughly 830 students, and $d = 0.20$ roughly
1,860. The effects this literature reports are substantially smaller: Schmitt
and Livingston \cite{schmitt2015} and Ventura et al.\ \cite{ventura2012} work
in the range $|r| < 0.20$, equivalent to $d < 0.41$. The present design could
not have detected any of them, so any null result here is uninformative with
respect to the harm hypothesis, and is a finding about the design rather than
the population.

\section{Discussion}

This study's central findings are a characterization and a boundary. Gaming here is near-universal but light: nearly nine in ten students play, yet the identified interval for mean weekly exposure, 4.5-7.7 hours, falls below the thresholds at which prior research locates decrement, roughly ten hours \cite{shirshov2023} and thirty \cite{mahmud2023}, under every possible coupling of frequency and session length. Behavioral indicators agree: 92.2\% never skipped class for gaming, 86.3\% reported balancing gaming and academics, and over half reported a GPA of 3.6 or above. This suggests a structural explanation for the literature's inconsistency: where Alzahrani and Griffiths \cite{alzahrani2024} find \emph{problematic} gaming associated with lower performance while broad measures yield negligible effects \cite{ventura2012}, a population where gaming is normative but low-intensity may lack the exposure contrast needed to detect harm. The relevant question is not whether students game but whether enough do so to matter, consistent with Ad\v{z}i\'{c} et al.\ \cite{adzic2021}, who found high-achieving Saudi students playing more while maintaining strong grades, and Camaganacan \cite{camaganacan2023}, who found no main effect of gaming tendency on GPA in a comparably female-majority sample.

The boundary (Sections~\ref{sec:bounds}, \ref{sec:power}) is that the GPA and study-hour associations are unidentified rather than absent: even with respondent-level data, the design could only detect $d = 0.73$, whereas the literature reports $d < 0.41$. Survey-based education research often relies on aggregate tabulations without a vocabulary for distinguishing an association not found from one not identifiable; partial identification \cite{manski2003} supplies one, and reporting the identified set alongside a design analysis is a transferable contribution.

Two secondary patterns stand out. First, 42.4\% of gaming respondents played late at night; although sleep itself was not measured, its documented link to reduced achievement \cite{hawi2018} makes it the highest-value addition to any follow-up. Second, self-assessments are in tension; 86.3\% report balancing gaming and academics, and only 28.1\% see it as harmful, yet 81.4\% would reduce gaming to improve performance, echoing Bu and Ding's \cite{bu2024} finding that underachievers use gaming compensatorily while high achievers treat it as enrichment; students may perceive gaming as a discretionary time cost even without perceiving it as harmful.

The sample matched ENMU-Portales enrollment on every externally verifiable dimension, unusual for a single-site convenience sample, though self-selection on gaming interest cannot be ruled out. Its profile differs markedly from samples that dominate this literature \cite{schmitt2015,shirshov2023,camaganacan2023}: 62.5\% female, 46.5\% nontraditional, mean age 29.0, and a quarter in graduate programs. Sex differences are substantive elsewhere; Suryawanshi et al.\ \cite{suryawanshi2021} found lower scores among male gamers with no female equivalent, and Hawi and Samaha \cite{hawi2024} found ADHD symptoms a stronger predictor in women, yet majority-female samples remain rare, making this near-universal, largely solitary play pattern a substantive addition independent of any association analysis \cite{hampton2021}.

Four takeaways follow for similar institutions. Screening on gamer status has no value near 90\% prevalence; intensity and timing are the informative triage variables. Framing matters: blanket harm messaging is poorly matched to a population where 92.2\% never miss class for gaming and 85.6\% use it to manage stress, so support framed around opportunity cost, not harm reduction, is likely to fit nontraditional students better. Sleep is the most actionable pathway, more tractable through existing wellness programming than total playtime \cite{hawi2018}. Finally, gamified learning has limited penetration here (83.8\% spend under an hour daily), indicating unmet capacity in a student body already comfortable with the medium.

\subsection{Limitations}
\label{sec:limitations}
This study has several limitations due to its cross-sectional design, reliance on self-reported GPA and gaming behavior, and single-site sampling, which preclude causal inference. In particular, Alzahrani and Griffiths \cite{alzahrani2024} highlight that poor performance can lead to problematic gaming, which this design cannot address. Additionally, the data set features aggregated marginal tables rather than respondent-level records, limiting the ability to analyze item associations. The design can only detect a difference between gamers and non-gamers at $d = 0.73$, so the absence of a null result does not imply no association. Furthermore, the daily gaming scale lacks options for varying hour ranges, while weekly study time is reported ordinally, with a significant portion of the sample placed in an open-top category. Lastly, for some single-select items like GPA and gamer status, response counts slightly exceed the base, with notable discrepancies for the weekday-versus-weekend and believed-impact items.

\section{Conclusion and Future Work}
\label{sec:conclusion}
 
Gaming at this rural Hispanic-serving institution was nearly universal (88.2\%) but light: the identified interval for mean weekly exposure, 4.5-7.7 hours, falls below the thresholds associated with academic decline in prior research, and direct academic disruption was rare. The gaming-performance association itself could not be estimated from these aggregate data; the identified set spans the null, and the design lacked the power to detect the effect sizes reported in this literature. By studying an understudied population of nontraditional and female students and by distinguishing an association that is found from one that is not identifiable.
 
Future work should focus on four key priorities: analyzing existing respondent-level data; targeting gaming intensity instead of the gamer/non-gamer status due to its high prevalence; directly measuring key factors like sleep and attendance; and considering competing demands such as employment and caregiving, especially since 46.5\% of students are nontraditional, with a mean age of 29. There are also opportunities to explore weekday versus weekend play, late-night gaming, and variations by gender identity and nontraditional status.

\bibliography{reference}

\end{document}